\documentclass[12pt]{article}
\usepackage[ukrainian,english]{babel}
\usepackage[cp1251]{inputenc}
\usepackage{doc}
\usepackage{amsmath}
\usepackage{amsfonts}
\usepackage{cmap}   
\usepackage{cite} 
\usepackage{fullpage} 
\usepackage[lmargin=0.6in,rmargin=0.6in,tmargin=0.6in,headsep=.2in]{geometry}
\usepackage{graphicx}
\usepackage{forloop}
\usepackage{etoolbox}
\usepackage{calc}
\usepackage{wrapfig,lipsum,booktabs} 
\usepackage{xtab} 
\usepackage[dvipsnames]{xcolor}
\usepackage[normalem]{ulem}
\usepackage{sectsty}
\usepackage{amsmath,amsfonts,amssymb,amsthm,epsfig,epstopdf,url,array}
\usepackage[retainorgcmds]{IEEEtrantools}
\usepackage{makeidx,epsfig,lscape}
\usepackage{xcolor,pict2e}

\usepackage[colorlinks=true]{hyperref}
\usepackage{doi}
\usepackage{orcidlink}

\usepackage{upgreek}
\usepackage{pgfplots}
\usepackage{float} 
\usepackage[sloped]{fourier}
\usepackage{comment}
\makeatother
\usepackage{makeidx}
\makeindex
\makeatletter
\renewcommand{\@biblabel}[1]{#1.}

\title{Context Trading in the G20 Context}
\author{N.S. Gonchar \orcidlink{0000-0003-0954-8948}, O.P. Dovzhyk\orcidlink{0000-0003-4098-1192},A.S. Zhokhin\orcidlink{0000-0002-8969-3928},\\ W.H. Kozyrsky\orcidlink{0000-0002-8969-3928}, A.P. Makhort\orcidlink{0000-0003-4098-1192}\\
	\\ \href{https://bitp.kiev.ua}{\color{blue}Bogolyubov Institute for Theoretical Physics of NAS of Ukraine}}

\date{}

\begin{document}
\maketitle

\begin{abstract}

\noindent Herein we give analysis of China -- Europe trading in the G20 context based on the previously suggested model of international trade. The model grounds on the general theory of economic equilibrium. Goods import by each of the countries involved creates the goods demand in the model. The structure of exports of each country creates the structure of goods supply. We have  proved that in such a model, given a certain structure of supply and demand, there exists a so-called ideal equilibrium state where the trade balance of each country is zero. Under some conditions for the supply and demand structure, an equilibrium state exists where each country have a strictly positive trade balance. For some structure of supply and demand, among the equilibrium states there are some differing from the ones described above. For such states, an inequitable distribution of income exists between the trading participants. We call such states degenerate ones. In the paper, applying previously suggested model of international trade, we analyse the dynamics of China -- Europe trade. We have shown that trade between these countries was not in a state of economic equilibrium. The found relative equilibrium price vector turned out to be very degenerate, which indicates the unequal exchange of goods at the market of considered countries. An analysis of the supply dynamics to the market of the European economies showes an increase in China's share. The same applies to the share of demand.

The paper contains a productive application of original concept for world trading description. The comprehensive model created on this ground with the criterion of complete market clearing, a constructive description of all equilibrium states, an original algorithm for finding equilibrium with the smallest excess supply and a method of coordinating the structures of demand and supply, under which international trade is fair, was used to analyze the trade of China with main European  productive economies. We present the results of the dynamics analysis for 2019--2022.
\vskip 5mm


\end{abstract}

\section{Introduction.}
	

The paper contains specific applications of the original concept of economic equilibrium research, laid down in [1], [2], [6]. In particular, in [6] a mathematical model of international trade was created based on the description of economic systems developed in [1], and all equilibrium states are described. International trade between countries largely depends on the policies pursued by the world's leading economies.

Thus, the existing customs barriers between states are a concentrated expression of the economic interests of certain countries. Another powerful reason for the influence on international trade is rooted in the technological differences of different economies. In general, everything causes very adverse consequences for the normal competitiveness of international trade and even dictates a distorted pricing policy, which can significantly deform interstate economic relations.
	
The model of world trade created in [6] is characterized by the possibility of an ideal equilibrium, in which the trade balance between all participants is zero. However not only such an equilibrium state is inherent in this model. The theorems of paper [6] proved the possibility of deformed economic equilibrium states very important in real economies in view of the possible approach of the global economy to recession.
	
Such degenerated states are characterized by an excess supply of a certain product, that can subsequently cause a decline in global trade. We parameterize the level of excess production by a certain indicator from zero to one. The lower it is, the further global trade is from fall.
	
In Section 2, we present the main theoretical and mathematical aspects of the model, that is the ground for further analysis of a particular economy against the background of international trade.
	
Section 3 analyzes China's international trade from the perspective of economic equilibrium. We have shown that the equilibrium state that should be established is far from the ideal equilibrium state.
	
We have calculated the level of recession depth in each period found that the evolution of this indicator contributed to the strengthening of the international currency.
	
We have analyzed  China's trade with major European economic partners, that highlights the dynamics of international trade.

Note that at the microeconomic level, a mathematical model of sustainable economic development is given in [21]. The monograph [19] contains a presentation of a new paradigm for describing the economy under uncertainty, that became the ground for a new model of international trade [18] and its successful application to the analysis of trade for the G20 countries.
	
A mathematical model of sustainable development at the macroeconomic level was created in [20], where the equation of monetary circulation was found, that combines the country's gross domestic product, the money supply in circulation and the National Bank's refinancing rate. In [22], the existence of an equilibrium state is proven, in which there is a positive trade balance between all countries trading with each other.

\section{Model of international trade}
	
Let us present the main aspects of the world trade model [6], based on the principles of the general theory of economic equilibrium.

We describe goods by a vector $x=(x_{1} ,\ldots ,x_{n} ),$ where $x_{i}$ is the number of units of the $i$-th good. If $\varepsilon _{i}$ is a unit of its measurement, then $x_{i} \varepsilon _{i} $ is its natural quantity. The price of a unit of the good $\varepsilon _{i},$ $i=\overline{1,n},$ is denoted by $p_{i}$. Then $p=(p_{1} ,\ldots ,p_{n} )$ is a vector of prices corresponding to the vector of goods $(\varepsilon _{1} ,\ldots ,\varepsilon _{n} )$ .
	
Let $i_{kj}^{s} $ be the number of units of import of the $s$-th good from the $j$-th country to the $k$-th country and $p_{s} i_{kj}^{s}$ is its value. Let also $e_{kj}^{s} $ be the number of units of export of the $s$-th good from the $k$-th country to the $j$-th country and $p_{s} e_{kj}^{s} $ is its value. Given these data, we introduce the demand $||c_{sk}^{1} ||_{s=1,k=1}^{n,M} ,$and supply $||b_{sk}^{1} ||_{s=1,k=1}^{n,M} ,$ matrices (in natural terms)

\begin{equation} \label{GrindEQ__1_} 
c_{sk}^{1} =\sum _{j=1}^{M} i_{kj}^{s} ,\quad b_{sk}^{1} =\sum _{j=1}^{M} e_{kj}^{s} ,\quad s=\overline{1,n},\quad k=\overline{1,M}, 
\end{equation} 

and suply vector $\psi ^{1} =\{ \psi _{s}^{1} \} _{s=1}^{n} ,$where 

\begin{equation} \label{GrindEQ__2_} 
\psi _{s}^{1} =\sum _{k=1}^{M} b_{sk}^{1},\quad s=\overline{1,n}.
\end{equation}

The profit of the \textit{k}-th country from its exports is given by the formula

\begin{equation} \label{GrindEQ__3_}
	D_{k} (p)=\sum _{s=1}^{n} p_{s} b_{sk}^{1} . 
\end{equation}

In these notations, economy equilibrium conditions in the international trade model has the form

\begin{equation} \label{GrindEQ__4_} 
\sum _{k=1}^{M} c_{sk}^{1} \frac{D_{k}(p)}{\sum _{s=1}^{n} c_{sk}^{1} p_{s} } \le \psi _{s}^{1} ,\quad s=\overline{1,n}.
\end{equation}

Trade statistics are usually presented in value form, therefore, it is convenient to present the set of inequalities \eqref{GrindEQ__4_} in value form
\begin{equation} \label{GrindEQ__5_}
 \sum _{k=1}^{M} c_{sk} \frac{D_{k} }{\sum _{s=1}^{n} c_{sk} } \le \psi _{s} ,\quad s=\overline{1,n},
\end{equation} 

where $\begin{array}{l} {c_{sk} =p_{s} c_{sk}^{1} ,\; \, b_{sk} =p_{s} b_{sk}^{1} ,\; \, \psi _{s} =p_{s} \psi _{s}^{1} ,\; } \\ {\, D_{k} =\sum _{j=1}^{M} \sum _{s=1}^{n} p_{s} e_{kj}^{s}.} \end{array}$
	
Vector $c_{k} =\{ c_{sk} \} _{s=1}^{n} ,\; k=\overline{1,M},$ is demand vector of $k$-th country, and vector$b_{k} =\{ b_{sk} \} _{s=1}^{n} ,\; k=\overline{1,M},$ is its supply vector.

The set of inequalities \eqref{GrindEQ__5_} must hold for each equilibrium price vector. The essential point is the presence or absence of a zero trade balance. Let us introduce a relative price vector $p_{0} =\{ p_{1}^{0} ,\ldots ,p_{n}^{0} \} ,$ satisfying inequalities

\begin{equation} \label{GrindEQ__6_}
\sum _{k=1}^{M} c_{sk} \frac{\sum _{s=1}^{n} p_{s}^{0} b_{sk} }{\sum _{s=1}^{n} p_{s}^{0}c_{sk} } \le \psi _{s} ,\quad s=\overline{1,n}. 
\end{equation}
	
This relative equilibrium vector $p_{0} =\{ p_{1}^{0} ,\ldots ,p_{n}^{0} \}$ characterizes the deviation of the model from its equilibrium. The reason for its occurrence is as follows: for the equilibrium price vector $p_{i}^{0} =1,\; i=\overline{1,n},$, the trade balance between countries should be zero, and inequalities \eqref{GrindEQ__5_} should turn into equalities. This is ideal. However, in order to identify factors that disrupt the trade balance (in particular, in the case of the use of extra duties by some countries) and destabilize the state of affairs, it is necessary to solve the system of inequalities \eqref{GrindEQ__6_}.

It was proved [8], that existence criterium for strictly positive solution to the set of equations 

\begin{equation} \label{GrindEQ__7_}
\sum _{i=1}^{l} c_{ki} \frac{\sum _{i=1}^{n} p_{i} b_{i} }{\sum _{i=1}^{n} p_{i} C_{i} } =\sum _{i=1}^{l} b_{ki} ,\quad k=\overline{1,n}, 
\end{equation}

in terms of vector $p$ is the existence of such strictly positive vector $y=\{ y_{i} \} _{i=1}^{l} ,$ that solves the set of equations 

\begin{equation} \label{GrindEQ__8_}
{\mathop{{\mathop{\sum }\limits^{l}} }\limits_{i=1}} c_{ki} y_{i} ={\mathop{{\mathop{\sum }\limits^{l}} }\limits_{i=1}} b_{ki} ,\; \; k=\overline{1,n}, 
\end{equation}

that there is strictly positive solution to the set of equations 

\begin{equation} \label{GrindEQ__9_}
\sum _{k=1}^{l} b_{ki}^{*} d_{k} =y_{i} d_{i} ,\quad y_{i} =\sum _{k=1}^{l} b_{ik}^{*} \quad i=\overline{1,l}. 
\end{equation}

for vector $d=\{ d_{i} \} _{i=1}^{l} $, lying in positive polyhedral conus created by vectors $C_{k}^{T} =\{ c_{ki} \} _{i=1}^{l} ,\; \; k=\overline{1,n},$ where matrix \textit{$B=|b_{ki} |_{k=1,i=1}^{n,l} $} has the form$B=CB_{1} ,$ with nonnegative non-decomposable   matrix \textit{$B_{1} =|b_{mi}^{*} |_{m=1,i=1}^{l} $}. Lying inside positive polyhedral conus means the existence of strictly positive solution \textit{$\alpha =\{ \alpha _{i} \} _{i=1}^{n} \in R_{+}^{n} $}for equations
\[\sum _{i=1}^{n} c_{ki} \alpha _{i} =d_{k} ,\quad k=\overline{1,l}.\]

This is background for the determination of such non-negative vector\textit{ $y=\{ y_{i} \} _{i=1}^{l} $} and non-empty subset$I\subseteq N,\; N=\{ 1,\ldots ,n\} ,$ that there hold equalities and inequalities\textit{}
\[\sum _{i=1}^{l} c_{ki} y_{i} =\sum _{i=1}^{l} b_{ki} ,\quad k\in I,\] 

\begin{equation} \label{GrindEQ__10_}
 \sum _{i=1}^{l} c_{ki} y_{i} <\sum _{i=1}^{l} b_{ki} ,\quad k\in N\backslash I, 
\end{equation}

non-negative vector $p_{0} $ exists, solving the set of equations 

\begin{equation} \label{GrindEQ__11_}
\frac{\sum _{s=1}^{n} p_{s}^{0} b_{sk} }{\sum _{s=1}^{n} p_{s}^{0} c_{sk} } =y_{i} ,\quad i=\overline{1,l}. 
\end{equation}

Equilibrium state has \textbf{degeneration multiplicity} $|N|-|I|,$ if equilibrium price vector $p_{0} \in R_{+}^{n} $ solves sets of equalities and inequalities \eqref{GrindEQ__10_}, \eqref{GrindEQ__11_} and solution of this system also has degeneration multiplicity $|N|-|I|.$

Let us describe strictly positive solutions for the set of equalities and inequalities of the form \eqref{GrindEQ__10_} [5]

\begin{equation} \label{GrindEQ__12_}
{\mathop{{\mathop{\sum }\limits^{l}} }\limits_{i=1}} c_{ki} z_{i} =b_{k} ,{\rm \; }\; {\rm \; \; }\; {\rm \; }k\in I, 
\end{equation}

\begin{equation} \label{GrindEQ__13_}
{\mathop{{\mathop{\sum }\limits^{l}} }\limits_{i=1}} c_{ki} z_{i} <b_{k} ,{\rm \; }\; {\rm \; \; }\; {\rm \; }k\in J, 
\end{equation}

where~\textit{$J=N\backslash I.$ }Introduce numbers$d_{i} ={\mathop{{\rm min}}\limits_{1\le k\le n}} \frac{b_{k} }{c_{ki} } ,{\rm \; }\; {\rm \; \; }\; {\rm \; }i=\overline{1,l}.$ Let strictly positive vector $b$ does not lie in the conus formed by vectors $c_{i} =\{ c_{ki} \} _{i=1}^{n} ,\; \; i=\overline{1,l},$ and ${\mathop{{\mathop{\sum }\limits^{l}} }\limits_{i=1}} c_{ki} >0,k=\overline{1,n},\; \; {\mathop{{\mathop{\sum }\limits^{n}} }\limits_{k=1}} c_{ki} >0,\; \; i=\overline{1,l}.$ Any non-negative solution to the set of equations \eqref{GrindEQ__12_} and iequalities \eqref{GrindEQ__13_} has the form  
\[z=\{ c\left(\alpha \right)\alpha _{i} d_{i}\} _{i=1}^{l} ,\] 

where $\alpha =\{ \alpha _{i} \} _{i=1}^{l} \in Q=\left\{\alpha =\{ \alpha _{i} \} _{i=1}^{l} ,\; \; \alpha _{i} \ge 0,\; \; {\mathop{{\mathop{\sum }\limits^{l}} }\limits_{i=1}} \alpha _{i} =1\right\},$$c\left(\alpha \right)={\mathop{{\rm min}}\limits_{1\le k\le n}} \frac{b_{k} }{[\mathop{\sum }\limits_{i=1}^{l} \alpha _{i} d_{i} c_{i} ]_{k} } \ge 1.$

The function $c\left(\alpha \right)$ is restricted and continuos on th set $Q.$

Inequalities in the set \eqref{GrindEQ__6_}
means the existence of excess supply. Let us present an algorithm to build equilibrium price vectors with excess ssupply.
Equilibrium price vector that partially clears the market (i.e. at excess supply), solves the setof equations

\begin{equation} \label{GrindEQ__14_}
\sum _{i=1}^{M} c_{ki} \frac{\sum _{s=1}^{n} p_{s}^{0} b_{sk} }{\sum _{s=1}^{n} p_{s}^{0} c_{sk} } =\sum _{i=1}^{M} b_{ki} ,\quad k\in I.
\end{equation}

The same vector $p_{0} $also solves the set of equations

\begin{equation} \label{GrindEQ__15_}
\sum _{i=1}^{M} c_{ki} \frac{\sum _{s=1}^{n} p_{s}^{0} b_{sk}^{0} }{\sum _{s=1}^{n} p_{s}^{0} c_{sk} }
=\bar{\psi }_{k} ,\quad k=\overline{1,n},
\end{equation}

where$b_{i}^{0} =\{ b_{ki}^{0} \} _{k=1}^{n} ,$$b_{ki}^{0} =b_{ki} ,\; k\in I,$$b_{ki}^{0} =y_{i} c_{ki} ,\; k\in N\backslash I,$ and \textbf{real consumption vector} $\bar{\psi }$ is introduced

\[\bar{\psi }\le \psi ,\quad \bar{\psi }=\{ \bar{\psi }_{k} \} _{k=1}^{n} ,\quad \psi =\{ \psi _{k} \} _{k=1}^{n} ,\quad \bar{\psi }_{k} =\sum _{i=1}^{l} c_{ki} y_{i} ,\quad \psi _{k} =\sum _{i=1}^{l} b_{ki} ,\] 

Note also that vector  \textit{$\{ y_{i} \} _{i=1}^{l} $} is called vector of satisfying consumer needs [1], its components are determined by \eqref{GrindEQ__11_}. Differences \textit{$\{ \bar{\psi }_{k} -\psi _{k} \} _{k=1}^{n} $ }directly related to values of excess supply. General solution to the set of equations \eqref{GrindEQ__15_} is vector $p_{1} =\{ p_{k}^{1} \} _{k=1}^{n} ,$~where$p_{k}^{1} =p_{k}^{0} ,\; k\in I,\; p_{k}^{1} =p_{k} ,\; k\in N\backslash I.$Components$p_{k} $are arbitrary. To remove this arbitrariness, one must introduce \textbf{generalised equilibrium} \textbf{price vector} 

\begin{equation} \label{GrindEQ__16_}
p_{1} =\{ p_{k}^{1} \} _{k=1}^{n} ,p_{k}^{1} =\frac{\sum _{k\in I} \, \psi _{k} }{\sum _{k\in I} \, \psi _{k} p_{k}^{0} } p_{k}^{0} ,\quad k\in I,\quad p_{k}^{1} =1,\quad k\in N\backslash I. 
\end{equation}

The real consumption vector allows us to assess the extent of the recession. Let us introduce the parameter of the recession level in the state of generalized relative equilibrium, dscribed by vector $p_{1}$.

\begin{equation} \label{GrindEQ__17_}
R=\frac{\sum _{s=1}^{n} p_{s}^{1} \left(\psi _{k} -\bar{\psi }_{k} \right)}{\sum _{s=1}^{n} p_{s}^{1} \psi _{k} } =\frac{\sum _{k\in N\backslash I} (\psi _{k} -\bar{\psi }_{k})}{\sum _{k\in N\backslash I} \psi _{k} }. 
\end{equation}
	
The parameter $R$ is the part of the goods in value form from the set $N\backslash I$ that did not find a consumer.

\section{China--Europe Trading}
	
In this Section we study China--Europe trade in the G20 context. Therefore, we consider trade between China and European countries from G20. We ground our analysis on statistical data presented in cost indicators [9, 10]. It is convenient to number them as: 1.  China, 2. Germany, 3. France, 4. the United Kingdom, 5. Italy. These countries trade among themselves by such goods: 1. Animal, 2. Vegetable, 3. FoodProd, 4. Minerals, 5. Fuels, 6. Chemicals, 7. PlastiRub, 8. HidesSkin, 9. Wood, 10. TextCloth, 11. Footwear, 12. StoneGlas, 13. Metals, 14. MachElec, 15. Transport, 16.  Miscellan.

During 2019--2022 years trade relations between 5 countries were in non equilibrium states. Each of these equilibrium states was far from ideal equilibrium and turned out to be highly degenerate. The degeneracy multiplicity was equal 14 during 2019--2021 years and 13 in 2022. We have introduced an important notion of generalized equilibrium price vector as a solution to a degenerate set of equations with real consumption. Using the notion of a generalized equilibrium vector, we have introduced a recession level parameter R. It characterizes the international exchange currency stability. The greater its value, the weaker the international exchange currency.
	
Below we give an analysis in the table form. There are showed the demand (import) and supply (export) parts of the k-th country for the goods exchanged by the 5 countries (Table 1) and the demand and supply parts of G20 countries for the k-th type of goods (Table 3). 
	
The share of China's imports from the G20 countries in 2019 was 0.153, the share of Germany was 0.073, France was 0.047, the United Kingdom was 0.053 and Italy was 0.033. In 2020, we see an increase in the share of China's imports to 0.166, Germany's to 0.076, and the United Kingdom's to 0.055, but there is a decrease in the share of France to 0.042 and Italy to 0.032. In 2021, the share of China's imports rose sharply to 0.172 and Italy increased to 0.034 (and 0.035 in 2022), while the shares of rest countries decreased: Germany -- 0.73, France -- 0.041, the United Kingdom -- 0.047. In 2022, the situation changed dramatically, the import share of China drop sharply to 0.152. 
The United Kingdom (0.048), Germany (0.072) and France (0.041)  maintains almost the same share as in the previous year.	
The main conclusion is that 2022 is a turning point for China's imports from the rest of the Europe's most developed countries.

The share of China's exports in the common market of goods exchanged by 5 countries in 2019 was 0.204, the share of Germany was 0.112, France was 0.045, the United Kingdom was 0.039 and Italy was 0.042. It should be noted that in the next 2020 and 2021 years the shares of China increased to 0.232 and 0.237 respectively. But in the same time we can see a drop in the share of Germany (0.111, 0.103), France (0.042, 0.040),  the United Kingdom (0.030, 0.027). Italy maintains almost the same share (0.042, 0.041) as in the previous year. In 2022, the situation continued dramatically for imports too. The share of China dropped sharply to 0.226, Germany to 0.092, France to 0.037, the United Kingdom to 0.026 and Italy to 0.039. It should be noted that last 4 countries have lower indicators in 2022 than they have in 2019. It should be noted that the shares of exports by China, Germany and Italy are higher than their shares of imports. At the same time, for France and Great Britain, the opposite is true -- imports exceed exports.

The largest shares of imports of goods from the G20 countries during 2019--2022 are MachElec, Fuels,Transport, Chemicals, Miscellan, Metals. Over the past two years ( 2021, 2022 ) there has been a sharp increase in imports of Fuels compared to 2020.
	
The largest shares of exports of goods from the G20 countries to the G20 countries during 2019--2022 were the following goods (MachElec, Transport, Miscellan, Chemicals, Fuels, Metals). In particular, in 2020, the supply of Fuels was slightly lower than the supply of Metals. However, in 2022, there was a significant increase in fuel supplies than the other specified goods, second only to MachElec.

\section{Conclusions}
The paper suggests an algorithm to build fair international trading. It grounds on the model of international trade given in [18]. To do this, we find the ratio between the exports and imports of trading countries, for which there is an ideal equilibrium such that the trade balance between all countries is zero. Under simple realistic assumptions about the behaviour of countries subject to tariff restrictions, we have proved that this leads to an increase in prices for goods traded between countries. In a less than ideal equilibrium, tariff restrictions can lead to a recession.
\vskip 10mm	
	\begin{tabular}{|p{0.2in}|p{1.0in}|p{0.5in}|p{0.4in}|p{0.3in}|p{0.4in}|p{0.5in}|p{0.4in}|p{0.4in}|p{0.4in}|} \hline 
		N – & \textbf{Country} & \multicolumn{4}{|p{1.6in}|}{\textbf{The share of import}} & \multicolumn{4}{|p{1.6in}|}{\textbf{The share of export}} \\ \hline 
		& \textbf{} & \textbf{2019} & \textbf{2020} & \textbf{2021} & \textbf{2022} & \textbf{2019} & \textbf{2020} & \textbf{2021} & \textbf{2022} \\ \hline 
		1 & \textbf{China} & 0.153 & 0.166 & 0.172 & 0.152 & 0.204 & 0.232 & 0.237 & 0.226 \\ \hline 
		2 & \textbf{Germany} & 0.073 & 0.076 & 0.073 & 0.072 & 0.112 & 0.111 & 0.103 & 0.092 \\ \hline 
		3 & \textbf{France} & 0.047 & 0.042 & 0.041 & 0.041 & 0.045 & 0.042 & 0.040 & 0.037 \\ \hline 
		4 & \textbf{TheUnited Kingdom} & 0.053 & 0.055 & 0.047 & 0.048 & 0.039 & 0.030 & 0.027 & 0.026 \\ \hline 
		5 & \textbf{Italy} & 0.033 & 0.032 & 0.034 & 0.035 & 0.042 & 0.042 & 0.041 & 0.039 \\ \hline 
	\end{tabular}
\vskip 7mm
\textbf{Table 1.} The part of import and export from G20 to G20, 2019 -- 2022. [9,10]

\begin{tabular}{|p{0.5in}|p{0.3in}|p{0.4in}|p{0.4in}|p{0.4in}|p{0.3in}|} \hline 
\textbf{2019} & Export &  &  &  &  \\ \hline 
\textbf{China} & 0,00 & 0,20 & 0,18 & 0,52 & 0,21 \\ \hline 
\textbf{Germany} & 0,52 & 0,00 & 0,65 & 0,73 & 0,48 \\ \hline 
\textbf{France} & 0,11 & 0,20 & 0,00 & 0,32 & 0,27 \\ \hline 
\textbf{UK} & 0,14 & 0,12 & 0,17 & 0,00 & 0,08 \\ \hline 
\textbf{Italy} & 0,07 & 0,16 & 0,29 & 0,22 & 0,00 \\ \hline 
\textbf{} & \textbf{China} & \textbf{Germany} & \textbf{France} & \textbf{UK} & \textbf{Italy} \\ \hline 
\textbf{2020} & Export &  &  &  &  \\ \hline 
\textbf{China} & 0,00 & 0,24 & 0,24 & 0,80 & 0,22 \\ \hline 
\textbf{Germany} & 0,48 & 0,00 & 0,66 & 0,84 & 0,47 \\ \hline 
\textbf{France} & 0,09 & 0,19 & 0,00 & 0,34 & 0,25 \\ \hline 
\textbf{UK} & 0,06 & 0,12 & 0,15 & 0,00 & 0,07 \\ \hline 
\textbf{Italy} & 0,06 & 0,17 & 0,31 & 0,27 & 0,00 \\ \hline 
\textbf{} & \textbf{China} & \textbf{Germany} & \textbf{France} & \textbf{UK} & \textbf{Italy} \\ \hline 
\textbf{2021} & Export &  &  &  &  \\ \hline 
\textbf{China} & 0,00 & 0,28 & 0,24 & 0,88 & 0,24 \\ \hline 
\textbf{Germany} & 0,43 & 0,00 & 0,64 & 0,80 & 0,49 \\ \hline 
\textbf{France} & 0,10 & 0,20 & 0,00 & 0,34 & 0,26 \\ \hline 
\textbf{UK} & 0,06 & 0,10 & 0,14 & 0,00 & 0,07 \\ \hline 
\textbf{Italy} & 0,06 & 0,19 & 0,32 & 0,27 & 0,00 \\ \hline 
\textbf{} & \textbf{China} & \textbf{Germany} & \textbf{France} & \textbf{UK} & \textbf{Italy} \\ \hline 
\textbf{2022} & Export &  &  &  &  \\ \hline 
\textbf{China} & 0,00 & 0,28 & 0,23 & 0,75 & 0,27 \\ \hline 
\textbf{Germany} & 0,38 & 0,00 & 0,62 & 0,72 & 0,50 \\ \hline 
\textbf{France} & 0,08 & 0,21 & 0,00 & 0,33 & 0,30 \\ \hline 
\textbf{UK} & 0,11 & 0,09 & 0,14 & 0,00 & 0,05 \\ \hline 
\textbf{Italy} & 0,06 & 0,19 & 0,32 & 0,25 & 0,00 \\ \hline 
\textbf{} & \textbf{China} & \textbf{Germany} & \textbf{France} & \textbf{UK} & \textbf{Italy} \\ \hline 
\end{tabular}
	
\vskip 7mm
	
\textbf{Table2.  }The part of import and export from G5 to G5 2019 -- 2022. [9,10]

	\begin{tabular}{|p{0.2in}|p{0.6in}|p{0.4in}|p{0.4in}|p{0.4in}|p{0.3in}|p{0.4in}|p{0.4in}|p{0.5in}|p{0.4in}|} \hline 
		No & \textbf{Goods} & \multicolumn{4}{|p{1.5in}|}{\textbf{The share of import}} & \multicolumn{4}{|p{1.7in}|}{\textbf{The share of export}} \\ \hline 
		& \textbf{} & \textbf{2019} & \textbf{2020} & \textbf{2021} & \textbf{2022} & \textbf{2019} & \textbf{2020} & \textbf{2021} & \textbf{2022} \\ \hline 
		1 & \textbf{Animal} & 0.015 & 0.017 & 0.015 & 0.015 & 0.017 & 0.018 & 0.016 & 0.016 \\ \hline 
		2 & \textbf{Vegetable} & 0.027 & 0.032 & 0.032 & 0.033 & 0.028 & 0.033 & 0.033 & 0.034 \\ \hline 
		3 & \textbf{FoodProd} & 0.025 & 0.028 & 0.025 & 0.025 & 0.026 & 0.029 & 0.026 & 0.025 \\ \hline 
		4 & \textbf{Minerals} & 0.024 & 0.029 & 0.035 & 0.026 & 0.022 & 0.027 & 0.031 & 0.023 \\ \hline 
		5 & \textbf{Fuels} & 0.108 & 0.082 & 0.107 & 0.150 & 0.080 & 0.061 & 0.082 & 0.146 \\ \hline 
		6 & \textbf{Chemicals} & 0.093 & 0.100 & 0.098 & 0.102 & 0.090 & 0.095 & 0.095 & 0.095 \\ \hline 
		7 & \textbf{PlastiRub} & 0.043 & 0.045 & 0.046 & 0.043 & 0.044 & 0.047 & 0.049 & 0.044 \\ \hline 
		8 & \textbf{HidesSkin} & 0.006 & 0.005 & 0.005 & 0.005 & 0.007 & 0.006 & 0.006 & 0.006 \\ \hline 
		9 & \textbf{Wood} & 0.021 & 0.021 & 0.021 & 0.021 & 0.022 & 0.022 & 0.022 & 0.021 \\ \hline 
		10 & \textbf{TextCloth} & 0.035 & 0.039 & 0.031 & 0.030 & 0.040 & 0.045 & 0.039 & 0.035 \\ \hline 
		11 & \textbf{Footwear} & 0.009 & 0.007 & 0.008 & 0.008 & 0.009 & 0.008 & 0.009 & 0.009 \\ \hline 
		12 & \textbf{StoneGlas} & 0.036 & 0.042 & 0.041 & 0.035 & 0.035 & 0.041 & 0.038 & 0.033 \\ \hline 
		13 & \textbf{Metals} & 0.062 & 0.061 & 0.070 & 0.070 & 0.064 & 0.064 & 0.075 & 0.074 \\ \hline 
		14 & \textbf{MachElec} & 0.278 & 0.284 & 0.272 & 0.257 & 0.262 & 0.272 & 0.260 & 0.241 \\ \hline 
		15 & \textbf{Transport} & 0.126 & 0.112 & 0.102 & 0.098 & 0.150 & 0.128 & 0.119 & 0.106 \\ \hline 
		16 & \textbf{Miscellan} & 0.086 & 0.088 & 0.084 & 0.075 & 0.096 & 0.095 & 0.093 & 0.084 \\ \hline 
	\end{tabular}
	
\vskip 7mm
	
\textbf{Table3. }The part of import and export of the k-th type of goods by all G20 countries, 2019 -- 2022. [9, 10]

\section{Abbreviations}
G20 -- The G20 (or Group of Twenty) is an international forum for the governments and central bank governors from 19 countries and the European Union (EU).
\section{Funding}
This work is partially supported by the Fundamental Research Program of the Department of Physics and Astronomy of the National Academy of Sciences of Ukraine "Building and researching financial market models using the methods of nonlinear statistical physics and the physics of nonlinear
phenomena N 0123U100362."
\section{Conflicts of Interest}
The authors declare no conflicts of interest.


\begin{thebibliography}{99}

\bibitem{Gonchar2008}Gonchar, N. S. (2008) Mathematical foundations of information economics. Bogolyubov Institute for Theoretical Physics, Kiev, 2008, 468p.   
\\(\doi{https://doi.org/10.48550/arXiv.2503.24257})

\bibitem{Gonchar2015} Gonchar, N. S., Zhokhin, A. S. and Kozyrski, W. H. (2015) General Equilibrium and Recession Phenomenon. American Journal of Economics, Finance and Management, 1, 559-573.  
\\(\doi{https://doi.org/10.48550/arXiv.1601.04949})

\bibitem{Gonchar2020} Gonchar N.S., Zhokhin A.S., Kozyrski
W.H. On peculiarities of Ukrainian economy
development. Cybernetics and Systems Analy-
sis. 2020. Vol. 56, N 3. P. 439–448.
\\(\doi{https://doi.org/10.1007/s10559-020-00259-0.})

\bibitem{Gonchar2022a} Gonchar, N. S. and Dovzhyk, O. P. On the
Sustainable Economy Development of Some
European Countries. Journal of Modern
Economy, 2022, 5, 1–14.
\\(\doi{https://doi.org/10.28933/jme-2021-12-0505})

\bibitem{Gonchar2024} Gonchar, N. S. Economy Function in the
Mode of Sustainable Development. Advances
in Pure Mathematics, 2024, 14, 242–282.
\\(\doi{https://doi.org/10.4236/apm.2024.144015})

\bibitem{Gonchar2023a} Gonchar, N. S. Economy Equilibrium and Sustainable Development. Advances in Pure Mathematics, 2023, 13, 316–346.
\\(\doi{https://doi.org/10.4236/apm.2023.136022})

\bibitem{Gonchar2023b} Gonchar, N. S. Mathematical Foundations of Sustainable Economy Development.
Advances in Pure Mathematics, 2023,13,
369–401.
\\(\doi{https://doi.org/10.4236/apm.2023.136024})

\bibitem{Gonchar2022b} Gonchar, N. S., Dovzhyk, O. P., Zhokhin, A. S., Kozyrski, W. H., and Makhort, A. P. International Trade and Global Economy.
Modern Economy, 2022, 13. 901–943.
\\(\doi{https://doi.org/10.4236/me.2022.136049})

\bibitem{wits}  World Integrated Trade Solution. WITS. Available from: \url{http://wits.worldbank.org/}
(accessed 6 October 2022).

\bibitem{oecd}  The Organization for Economic Cooperation and Development.OECD. Available from: \url{https://www.oecd.org/} (accessed 6
October 2022).

\end{thebibliography}
\end{document}